\documentclass[11pt]{article}
\usepackage[preprint]{acl}
\usepackage{times}
\usepackage{latexsym}
\usepackage[T1]{fontenc}
\usepackage[utf8]{inputenc}
\usepackage{microtype}
\usepackage{inconsolata}
\usepackage{graphicx}
\usepackage{booktabs}
\usepackage{placeins}
\usepackage{amsmath,amssymb,mathtools,amsthm}
\usepackage{algorithm}
\usepackage{algorithmic}
\usepackage{tikz}
\usetikzlibrary{arrows.meta,positioning,fit,matrix,calc}
\usepackage{pgfplots}
\pgfplotsset{compat=1.16}
\usepackage{listings}
\usepackage{tabularx}
\usepackage[capitalize,noabbrev]{cleveref}
\newcommand{\method}{\scalebox{0.92}{\textsf{AFALens}}}

\newcommand{\argmax}{\operatorname*{arg\,max}}

\definecolor{evidenceblue}{RGB}{35,87,137}
\definecolor{structureorange}{RGB}{157,88,34}
\title{Read Forward, Diagnose Backward: Decoupling Decisions in Multi-Agent Failure Attribution}
\author{
    Xinrui He$^{1}$
    \quad Mayank Darbari$^{2}$
    \quad Jingrui He$^{1}$
    \quad Liang Wu$^{2}$ \\
    $^{1}$University of Illinois Urbana-Champaign
    \quad $^{2}$Nokia \\
    \small\texttt{\{xhe33,jingrui\}@illinois.edu} \\
    \small\texttt{\{mayank.darbari,liang.wu\}@nokia.com}
}
\hypersetup{
  pdftitle={Read Forward, Diagnose Backward: Decoupling Decisions in Multi-Agent Failure Attribution},
  pdfauthor={Xinrui He, Mayank Darbari, Jingrui He, Liang Wu}
}
\begin{document}
\maketitle

\begin{abstract}
Multi-agent systems tackle complex tasks by dividing
work among agents that rely on one another's
intermediate results.
In such systems, errors can propagate across agents,
obscuring their origins, and different mistakes can
lead to similar outcomes while requiring different
corrections.
Accurate failure attribution is therefore essential
for targeted debugging and system improvement.
Moreover, pinpointing the decisive step is often challenging,
and inferring the responsible agent from this step
can lead to errors in both predictions.
We find that reversing this order by identifying
the agent first improves failure localization on Who\&When Pro.
Motivated by this finding, we propose \method{},
a training-free framework that decouples agent
identification from the subsequent diagnosis of
when and how the error occurred.
Using a single large language model (LLM) judge,
\method{} examines an execution trace from two
complementary perspectives.
Reading forward, the judge identifies the responsible
agent (\emph{Who}) based on how predictable each
action was given the information available at the time.
Diagnosing backward, it revisits the agent's actions
in light of the completed execution to locate the
decisive step (\emph{When}) and identify the error
mode (\emph{What}).
Experiments with five LLM judges on Who\&When Pro
and AEGIS demonstrate improvements in all three
tasks and their joint accuracy, while shared-prefix
execution reduces the number of input tokens
processed by approximately 85\%.
\end{abstract}

\section{Introduction}

Multi-agent systems tackle complex tasks by dividing work among agents with complementary roles, such as planning, information gathering, and tool use \citep{hong2024metagpt}. By exchanging intermediate results, these agents can coordinate their efforts toward a shared goal \citep{wu2024autogen}. However, this collaboration also makes failures difficult to diagnose. Similar incorrect outcomes may arise from an erroneous assumption, a mistaken tool call, or a breakdown in coordination, each requiring a different correction. Identifying where and why an execution went wrong is therefore essential for targeted debugging \citep{whowhen,pro}. Such feedback can also help self-evolving agents refine their skills \citep{zhang2026agentracer,li2026forthandback} and guide decisions about which components to revise during recursive self-improvement (RSI) \citep{zhang2026dgm,wu2026coevorsi}.

\begin{figure}[t]
    \centering
    \includegraphics[width=\linewidth]{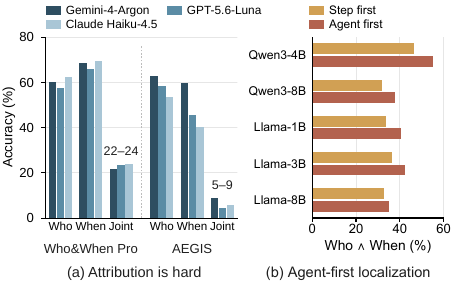}
    \caption{\textbf{Attribution difficulty and the order of localization decisions.}
    (a) Commercial LLM judges struggle to identify Who and When, with low accuracy when all three attribution fields must be correct (Joint).
    (b) On Who\&When Pro,
selecting the agent before the step improves
Who $\land$ When accuracy across all LLM judges.}
    \label{fig:teaser2}
\end{figure}

\emph{Automated failure attribution} (AFA) seeks to identify the responsible agent (Who), the step at which the error was introduced (When), and the error category (What) from an execution trace \citep{whowhen,pro}.
This task is challenging because an error introduced by one agent may only become apparent in the actions of subsequent agents.
Accurate attribution therefore requires distinguishing the original mistake from its downstream consequences and understanding what went wrong at that step.

 Existing approaches rely on large language model (LLM) judges to attribute failures through direct prompting, incremental inspection, or search over the execution trace \citep{whowhen,pro}.
However, even commercial LLMs struggle to identify Who and When (\Cref{fig:teaser2}(a)), achieving only 5 to 24\% Joint accuracy under All-at-Once prompting.
Recent work suggests that an LLM's internal signals can provide more informative evidence for failure localization than its generated response.
For example, MI4AFA recovers the correct error step from a judge's hidden states even when its generated response identifies the wrong step \citep{zheng2026mechanistic}.
MASPrism further demonstrates that predictive likelihood and attention can localize failures more accurately than direct prompting \citep{masprism}.

A natural way to leverage a judge's internal signals is to first locate the erroneous step (When) and then identify the agent that performed it (Who).
However, pinpointing the exact step that led to a failure is often challenging, and incorrectly identifying the step may also lead to assigning responsibility to the wrong agent.
This raises a natural question: \emph{Can we improve
failure attribution by decoupling these decisions?}
An agent's mistake may be apparent across several of
its actions, even when the exact step at which it
originated remains unclear.
We can therefore first identify the responsible agent
and subsequently revisit its actions in light of the
completed execution to determine when the error
occurred and what went wrong. Our analysis on multi-agent traces from Who\&When Pro
Text supports this intuition.
As shown in \Cref{fig:teaser2}(b), identifying the
responsible agent first and then ranking its steps
improves the accuracy of predicting Who and When
together across all five LLM judges compared with
ranking all steps directly.

To this end, we propose \method{}, a training-free framework for automated failure attribution that examines a single execution trace from two complementary perspectives, \emph{read forward and diagnose backward}, using one LLM judge.
\emph{Reading forward}, we measure the surprisal of each action given the information available to the acting agent.
To account for error propagation, we discount actions whose visible predecessors exhibit high surprisal and identify the agent with the highest discounted score.
\emph{Diagnosing backward}, we revisit the selected agent's actions in light of the completed execution.
For each candidate step, we measure how much observing the recorded actions changes the judge's support for attributing the failure to that step.
We combine this retrospective support with surprisal to identify when the error occurred.
Finally, we determine what went wrong by evaluating each error category against the selected action using its definition and category name. Experiments with five LLM judges on Who\&When Pro and AEGIS demonstrate that \method{} consistently shows strong performance against existing approaches.
By sharing common prefixes across attribution queries, \method{} further reduces the number of input tokens processed by approximately 85\% compared with evaluating each query independently.

Our contributions are threefold:
\begin{itemize}
    \item We decouple agent and step selection and show that identifying the responsible agent first improves failure localization on multi-agent traces in Who\&When Pro.

    \item We propose \method{}, a training-free framework that examines a single trace from two complementary perspectives, reading forward to identify the responsible agent and diagnosing backward to determine when and how the error occurred.

    \item Experiments with five LLM judges on Who\&When Pro and AEGIS demonstrate improvements in predicting Who, When, and What, both individually and jointly. Shared-prefix execution further reduces the number of input tokens by approximately 85\%.
\end{itemize}

\section{Problem Formulation}
\label{sec:problem}

Given a task $q$, we represent a multi-agent execution as a trace $E=(q,e_1,\ldots,e_T)$ of $T$ events in recorded order. Each event $e_t=(c_t,a_t,x_t)$ consists of a step identifier $c_t$, the acting agent $a_t$, and the recorded content $x_t$, such as reasoning or a tool call.
Since agents may act in parallel, an agent may not observe every preceding event. We therefore denote by $V_t\subseteq\{1,\ldots,t-1\}$ the indices of preceding events visible to $a_t$ at
step $c_t$.

Given a failed execution trace $E$ and a taxonomy of error modes $\mathcal{D}=\{d_m\}_{m=1}^{M}$, where $d_m$ defines error mode $m$, automated failure attribution aims to predict a triple $(\hat{a},c_{\hat{t}},\hat{m})$ \citep{whowhen,pro,aegis}. Here, $\hat{t}$ indexes the event at which the decisive error was introduced. The triple identifies the responsible agent $\hat{a}=a_{\hat{t}}$ (\emph{Who}), the corresponding step $c_{\hat{t}}$ (\emph{When}), and the error mode $\hat{m}$ that best describes the mistake at that step (\emph{What}).

\begin{figure*}[t]
    \centering
    \includegraphics[width=\textwidth]{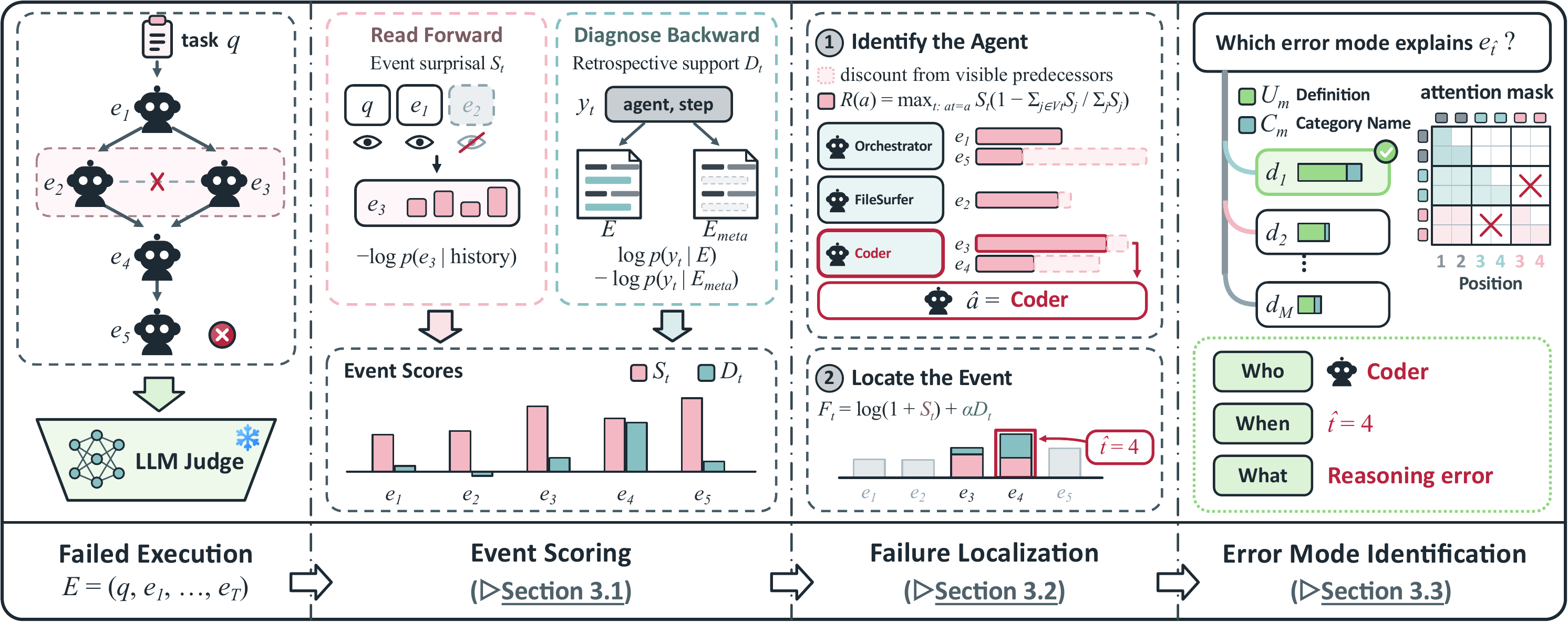}
\caption{\textbf{Overview of \method{}.}
Reading forward, we use discounted action surprisal to identify the responsible agent (Who).
Diagnosing backward, we combine surprisal with retrospective support from the completed execution to locate the decisive step (When) among that agent's actions.
We then examine error definitions and category names to determine what went wrong at that step (What).}
    \label{fig:main}
\end{figure*}

\section{AFALens}
\label{sec:safari}

An error introduced by one agent may propagate to subsequent agents.
To distinguish the source of an error from its downstream consequences, \method{} examines a single execution trace from two complementary perspectives (\Cref{fig:main}).
Reading forward, we measure how surprising each action is given the information available to the acting agent at the time.
Diagnosing backward, we assess how strongly the completed execution supports attributing the failure to each candidate event (Section~3.1).
We use discounted surprisal to identify the responsible agent (\textit{Who}) and then combine surprisal with retrospective support to locate the decisive step (\textit{When}) among that agent's actions (Section~3.2).
Finally, we extend the backward diagnosis to determine which error mode (\textit{What}) best explains the selected action (Section~3.3).

\subsection{Two Perspectives on a Single Trace}
\label{sec:safari-evidence}

\paragraph{Forward Perspective.}  We ask how predictable each action was given the information available to the acting agent at the time. When an agent makes a mistake, its action may deviate from what we would expect given the information available to it. Subsequent agents, however, may act predictably based on the incorrect information they receive. Therefore, evaluating each action in its own context helps us distinguish the agent that introduced the error (Who) from those that propagated it.

Specifically, let $H_t$ denote the context consisting of the task $q$, the events indexed by $V_t$ in recorded order, and the current step and agent $(c_t,a_t)$.
We measure the predictability of the recorded action $x_t$ through its mean token surprisal,
\begin{equation}
    S_t = -\frac{1}{|x_t|}
    \sum_{i=1}^{|x_t|}
    \log p_\theta(x_{t,i}\mid H_t,x_{t,<i}).
    \label{eq:safari-surprisal}
\end{equation}

A higher $S_t$ indicates that the judge finds the action less predictable given $H_t$.
Since parallel agents may not observe one another's actions, we mask all preceding events outside $V_t$ at every step.
In \Cref{sec:afalens-localization}, we use both $S_t$ and the surprisal of preceding events visible to $a_t$ to identify the responsible agent (Who).

\medskip
\noindent

\paragraph{Backward Perspective.}
We ask how strongly the completed trace supports a diagnosis of the failure.
Since complex reasoning can make even a correct action
difficult for the judge to predict, a high surprisal
score does not necessarily indicate an error.
We therefore examine the consequences of these actions in the completed execution to identify the decisive step (\emph{When}).
Having identified this step, we further examine the agent's action in light of the original task to determine which error mode best describes the mistake (\emph{What}).

Specifically, for each event $e_t$, we construct a candidate event attribution $y_t$ indicating that agent $a_t$ first introduced the error at step $c_t$.
Since the judge may favor certain agents or steps even before observing their actions, we compare the likelihood of the same event attribution with and without the recorded actions. Let $E_{\mathrm{meta}}$ denote the execution trace obtained by replacing each event's content with a common placeholder while retaining the task, step identifiers, and agent names.
We compute the retrospective support for $e_t$ as
\begin{equation}
    D_t = \ell_\theta(y_t\mid E)
        - \ell_\theta(y_t\mid E_{\mathrm{meta}}),
    \label{eq:safari-support}
\end{equation}

where $\ell_\theta$ denotes the mean log probability of the answer tokens.
A positive $D_t$ indicates that the judge assigns a higher likelihood to the attribution after observing the recorded actions. We provide an example of a candidate attribution and further details on how we score it in Appendix~\ref{app:scale}.

In \Cref{sec:afalens-localization}, we combine $D_t$ with $S_t$ to identify the step at which the selected agent introduced the error (When).
In \Cref{sec:safari-mode}, we further extend this backward perspective to identify the error mode (What) by assessing how strongly the evidence at the selected step supports each candidate error mode.

\subsection{Identifying Who and When}
\label{sec:afalens-localization}

To identify the responsible agent (\emph{Who}) and the decisive step (\emph{When}), a straightforward approach is to first locate the event that introduced the error and then identify its acting agent. However, pinpointing the decisive step can be particularly challenging, and an incorrect prediction may also lead to assigning responsibility to the wrong agent.

In practice, an agent's misunderstanding of the task may manifest itself in several of its actions, even when the error originates at a particular step. Any of these actions may help identify the responsible agent, which in turn narrows the search for the decisive step. We therefore first identify the responsible agent by accounting for how errors propagate across agents. We then narrow the search to its own actions and examine them in light of the completed execution to locate the decisive step. In \Cref{sec:failure_localization}, we empirically compare this agent-first approach with directly ranking all steps in the execution trace.

\paragraph{Identifying the responsible agent (Who).}
An agent may take an unexpected action because it received an incorrect result from another agent.
We therefore need to distinguish agents that introduce an error from those that act on an earlier mistake. Specifically, we discount the surprisal of each action by the fraction of the trace's total surprisal contributed by the actions the agent had already observed.
Since a single mistake can lead to failure even when an agent performs its other tasks correctly, we assign each agent the highest discounted score among its actions,
\begin{equation}
    R(a) = \max_{t:\,a_t=a}
    S_t \left(
        1 -
        \frac{\sum_{j \in V_t} S_j}
             {\sum_{j=1}^{T} S_j}
    \right).
    \label{eq:safari-responsibility}
\end{equation}

An action retains its full score when it has no visible predecessors.
The greater the share of total surprisal contributed by its visible predecessors, the larger the discount.
In particular, parallel agents that cannot observe each other's actions do not discount one another.
We set the fraction to zero if all $S_t$ are zero and select the responsible agent as $\hat{a}=\argmax_a R(a)$.

\paragraph{Identifying the decisive step (When).}
Having identified the responsible agent $\hat{a}$, we narrow our search to the steps taken by this agent. While several actions may reflect the same underlying mistake and provide evidence of the agent's responsibility, locating the decisive step requires distinguishing the action that introduced the error from those that followed from it. We therefore revisit the agent's actions from the backward perspective to examine how strongly the completed execution supports attributing the failure to each candidate step. Specifically, for each event $e_t$ with $a_t=\hat{a}$, we combine its surprisal $S_t$ with its retrospective support $D_t$ to obtain
\begin{equation}
    F_t = \log(1+S_t) + \alpha D_t,
    \label{eq:safari-combined}
\end{equation}
Directly adding the two scores may cause an exceptionally surprising action to dominate the ranking, even when the completed execution provides stronger evidence for another action.
We therefore apply a logarithmic transformation to $S_t$ to reduce large differences in surprisal while preserving the relative ordering of actions. The coefficient $\alpha$ controls the contribution of retrospective support.
To account for differences in scale between the two scores, we set $\alpha=\min\{1,\sigma(S)/\sigma(D)\}$, where $\sigma$ denotes the standard deviation across events in the trace. We set $\alpha=1$ if either score is constant.

Finally, we select the highest-scoring event among the actions of $\hat{a}$,
\begin{equation}
    \hat{t} = \arg\max_{t:\,a_t=\hat{a}} F_t.
    \label{eq:safari-event}
\end{equation}
We return the corresponding step $c_{\hat{t}}$ and further examine the selected action $x_{\hat{t}}$ to determine what went wrong (\Cref{sec:safari-mode}).

\subsection{Diagnosing What Went Wrong}
\label{sec:safari-mode}

Different errors can lead to the same incorrect outcome but require different corrections. Having identified the responsible agent and the decisive step, we continue our backward diagnosis by asking which error mode (\emph{What}) best describes the agent's mistake at that step. To make this decision independent of label order, we score each error mode without presenting the judge with an ordered list of candidates.

\paragraph{Evaluating error definitions.} We first examine how well each error definition describes the selected action. Let $E_{\hat t}$ denote the task, the selected event, its position in the execution trace, and the number of subsequent events. We evaluate each error category $m$ separately by asking the LLM judge whether its definition $d_m$ matches the error at the selected step. We measure the agreement between the action and the definition through the log-odds of a positive response,
\begin{equation}
  U_m=\log\frac{p_\theta(\text{Yes}\mid E_{\hat t},d_m)}
                     {p_\theta(\text{No}\mid E_{\hat t},d_m)}.
  \label{eq:safari-definition}
\end{equation}

\paragraph{Distinguishing error categories.} Multiple error definitions may describe similar actions.
Moreover, the judge may favor certain categories even before observing the action.
To account for this preference, we examine how observing the action changes the likelihood of each category name. Let $\pi_m(z)$ denote the probability assigned to category $m$ among the predefined error categories given context $z$.
To compute $\pi_m(z)$, we organize the category names into a prefix tree.
For each prefix, we consider only the tokens that can appear next in the category names and normalize their probabilities.
We obtain $\pi_m(z)$ by multiplying these probabilities along the corresponding path, as detailed in Appendix~\ref{app:names}. 

Similarly, we construct $E_{\hat{t},\mathrm{meta}}$ by removing the selected event's content from $E_{\hat{t}}$. To account for differences in the distribution of scores across contexts, we standardize $\log \pi_m(z)$ across all error modes separately for each context $z$ and denote the resulting score by $Z_m(z)$. We measure the change in relative support for category $m$ as
\begin{equation}
C_m = \frac{Z_m(E_{\hat{t}}) - Z_m(E_{\hat{t},\mathrm{meta}})}{L_m},
\end{equation}
where $L_m$ is the number of tokens in the category name. A positive $C_m$ indicates that observing the action increases the judge's relative preference for category $m$.

To bring the two scores to a common scale, we convert the definition score $U_m$ into its percentile rank $r_m$ across error modes and apply a sigmoid function to the category name score $C_m$. We combine the two scores to identify the error type as $\hat{m} = \arg\max_m r_m \cdot \operatorname{sigmoid}(C_m)$. The final attribution $(\hat{a}, c_{\hat{t}}, \hat{m})$ identifies the responsible agent, the step at which the error occurred, and the type of error.

\paragraph{Shared-prefix execution.}
Both stages of backward diagnosis involve evaluating multiple candidates given the same context. When computing retrospective support $D_t$, candidate attributions share the same execution trace. Similarly, when computing $U_m$ and $C_m$, candidate error modes share the same information about the selected event. To reduce repeated computation, we organize the corresponding inputs into prefix trees, allowing the judge to process each common prefix once and score the remaining tokens in parallel. Each token attends only to itself and its ancestors in the tree, preserving the original context of each input. We illustrate how the attention mask and position IDs implement this shared execution in Appendix~\ref{app:packing}.

\begin{table}[t]
\centering
\small
\setlength{\tabcolsep}{3pt}
\begin{tabular*}{\linewidth}{@{\extracolsep{\fill}}lrrr@{}}
\toprule
Dataset & Traces & Frameworks & Error modes \\
\midrule
Who\&When Pro & 6,257 & 8 & 17 \\
AEGIS         & 1,826 & 1 & 14 \\
\bottomrule
\end{tabular*}
\caption{Dataset statistics for Who\&When Pro Text
and the MacNet subset of AEGIS.}
\label{tab:benchmark_stats}
\end{table}

\section{Experiments}
\label{sec:safari-experiments}

In this section, we comprehensively evaluate how well \method{} locates the source of a failure and explains what went wrong. The experiments mainly address four questions.

\begin{list}{}{\settowidth{\labelwidth}{\textbf{RQ4.}}%
    \setlength{\leftmargin}{\dimexpr\labelwidth+\labelsep\relax}%
    \setlength{\itemsep}{2pt}%
    \setlength{\parsep}{0pt}%
    \setlength{\topsep}{3pt}}
    \item[\textbf{RQ1.}] How accurately does \method{} predict Who, When, and What, individually and jointly?
    \item[\textbf{RQ2.}] How do the two perspectives help identify the responsible agent and the decisive event?
    \item[\textbf{RQ3.}] Once the judge locates the failure, how well does it identify the correct error mode?
    \item[\textbf{RQ4.}] How fast and efficient is \method{} compared with the baselines?
\end{list}

\begin{table*}[t]
\centering
\frenchspacing
\caption{Failure attribution (\%). \textbf{Bold} and \underline{underlining} mark the best and second-best distinct scores for each judge.}
\label{tab:afalens-2}
\fontsize{9}{9.6}\selectfont
\setlength{\tabcolsep}{6pt}
\setlength{\aboverulesep}{1.45pt}
\setlength{\belowrulesep}{1.45pt}
\renewcommand{\arraystretch}{1}
\resizebox{\textwidth}{!}{%
\begin{tabular}{@{}llrrrrrrrrrr@{}}
\toprule
 & & \multicolumn{5}{c}{Who\&When Pro} & \multicolumn{5}{c}{AEGIS}\\
\cmidrule(lr){3-7}\cmidrule(l){8-12}
Backbone & Method & Who & When & What & Joint & All & Who & When & What & Joint & Mean\\
\midrule
Qwen3-4B & All-at-Once & 45.61 & \underline{42.77} & 3.61 & 4.35 & 3.71 & \underline{36.25} & \underline{33.02} & \underline{4.57} & \underline{2.41} & \underline{24.62}\\
 & Step-by-Step & 51.80 & 29.12 & 2.56 & 1.20 & 2.58 & 0.22 & 0.22 & 1.74 & 0.00 & 0.73\\
 & Binary Search & 31.60 & 23.35 & 1.79 & 0.88 & 0.72 & 1.92 & 0.49 & 3.49 & 0.00 & 1.97\\
 & Sequential & 37.63 & 39.28 & \underline{7.76} & \underline{6.82} & \underline{6.62} & 2.57 & 11.77 & 2.99 & 0.22 & 5.78\\
 & VerifyMAS-ZS & 5.84 & 6.95 & 6.48 & 1.05 & 1.68 & 3.07 & 4.11 & 3.25 & 0.49 & 3.47\\
 & MASPrism & \underline{53.22} & 33.62 & -- & -- & -- & 9.36 & 5.37 & -- & -- & --\\
 & \method & \textbf{67.66} & \textbf{57.32} & \textbf{10.67} & \textbf{8.71} & \textbf{10.17} & \textbf{42.39} & \textbf{33.90} & \textbf{6.25} & \textbf{4.33} & \textbf{27.51}\\
\midrule
Qwen3-8B & All-at-Once & 41.97 & 35.72 & 4.09 & 1.66 & 1.36 & \underline{35.93} & \underline{34.78} & 3.37 & \underline{1.48} & \underline{24.69}\\
 & Step-by-Step & 47.79 & 28.98 & 3.15 & 1.15 & 2.91 & 0.44 & 0.27 & 1.53 & 0.00 & 0.75\\
 & Binary Search & 32.87 & 34.19 & 2.57 & 2.40 & 3.61 & 4.60 & 0.49 & 2.71 & 0.00 & 2.60\\
 & Sequential & 41.36 & \underline{41.83} & \underline{9.38} & 7.51 & 6.22 & 9.26 & 9.36 & 3.27 & 0.88 & 7.30\\
 & VerifyMAS-ZS & 38.92 & 35.37 & 9.13 & \underline{7.96} & \underline{8.16} & 4.11 & 10.90 & \underline{5.68} & 0.22 & 6.90\\
 & MASPrism & \underline{55.20} & 34.61 & -- & -- & -- & 7.06 & 4.05 & -- & -- & --\\
 & \method & \textbf{67.13} & \textbf{56.08} & \textbf{12.15} & \textbf{9.48} & \textbf{11.56} & \textbf{47.32} & \textbf{44.80} & \textbf{8.77} & \textbf{7.67} & \textbf{33.63}\\
\midrule
Llama-3.2-1B & All-at-Once & 6.67 & 1.80 & 0.22 & 0.00 & 0.00 & 0.05 & 2.19 & 0.37 & \underline{0.00} & 0.87\\
 & Step-by-Step & 0.00 & 4.16 & 0.00 & 0.00 & 0.00 & 0.00 & 3.78 & 0.00 & \underline{0.00} & 1.26\\
 & Binary Search & 17.27 & 21.69 & 0.60 & \underline{0.16} & \underline{0.11} & 11.72 & \underline{11.94} & 0.00 & \underline{0.00} & \underline{7.89}\\
 & Sequential & 5.29 & 0.81 & 0.77 & 0.00 & 0.00 & 0.71 & 0.16 & 2.37 & \underline{0.00} & 1.08\\
 & VerifyMAS-ZS & 12.85 & 5.50 & \underline{0.91} & 0.13 & 0.05 & 0.05 & 1.15 & \underline{3.42} & \underline{0.00} & 1.54\\
 & MASPrism & \underline{58.03} & \underline{36.52} & -- & -- & -- & \underline{17.96} & 7.06 & -- & -- & --\\
 & \method & \textbf{62.93} & \textbf{41.93} & \textbf{5.32} & \textbf{2.11} & \textbf{3.65} & \textbf{45.18} & \textbf{42.94} & \textbf{5.10} & \textbf{3.45} & \textbf{31.07}\\
\midrule
Llama-3.2-3B & All-at-Once & 11.75 & 12.63 & 3.50 & 0.94 & 0.59 & 14.46 & 18.02 & \underline{4.08} & 0.44 & 12.19\\
 & Step-by-Step & 32.38 & 23.61 & 3.07 & 1.07 & 1.41 & \underline{29.90} & \underline{19.44} & 3.23 & \underline{0.49} & \underline{17.52}\\
 & Binary Search & 26.12 & 22.70 & 2.90 & 0.86 & 0.86 & 1.59 & 1.10 & 0.33 & 0.00 & 1.01\\
 & Sequential & 12.77 & 13.39 & \underline{4.60} & 2.13 & 1.43 & 0.11 & 7.34 & 1.90 & 0.00 & 3.11\\
 & VerifyMAS-ZS & 11.07 & 17.39 & 4.48 & \underline{2.86} & \underline{1.73} & 0.60 & 13.58 & 3.24 & 0.00 & 5.81\\
 & MASPrism & \underline{56.20} & \underline{36.44} & -- & -- & -- & 16.92 & 6.13 & -- & -- & --\\
 & \method & \textbf{63.55} & \textbf{46.89} & \textbf{9.07} & \textbf{3.61} & \textbf{4.94} & \textbf{46.50} & \textbf{44.09} & \textbf{5.60} & \textbf{6.85} & \textbf{32.06}\\
\midrule
Llama-3.1-8B & All-at-Once & 38.50 & 42.14 & 10.35 & \underline{7.43} & 6.80 & \underline{25.14} & \underline{21.91} & \underline{6.46} & \underline{1.26} & \underline{17.83}\\
 & Step-by-Step & 42.87 & 33.67 & 3.34 & 1.37 & 1.53 & 7.12 & 5.09 & 3.08 & 0.44 & 5.10\\
 & Binary Search & 25.98 & 37.58 & 3.49 & 1.77 & 2.02 & 17.52 & 12.98 & 2.45 & 0.49 & 10.98\\
 & Sequential & 13.45 & 20.64 & 4.13 & 2.70 & 2.27 & 2.46 & 12.92 & 5.18 & 0.05 & 6.86\\
 & VerifyMAS-ZS & 39.36 & \underline{42.79} & \underline{10.76} & \textbf{8.79} & \underline{7.31} & 12.98 & 10.73 & 3.75 & 0.22 & 9.16\\
 & MASPrism & \underline{56.42} & 36.09 & -- & -- & -- & 16.05 & 6.68 & -- & -- & --\\
 & \method & \textbf{64.35} & \textbf{52.27} & \textbf{12.72} & 7.30 & \textbf{9.17} & \textbf{47.43} & \textbf{45.18} & \textbf{7.12} & \textbf{7.28} & \textbf{33.24}\\
\bottomrule
\end{tabular}%
}
\end{table*}

\paragraph{Benchmarks.}
We evaluate \method{} on Who\&When Pro Text (Pro) \citep{pro} and the MacNet subset of AEGIS \citep{aegis} (Table~\ref{tab:benchmark_stats}).
We select MacNet because it is the only framework in
AEGIS that provides message-level injection annotations,
allowing us to identify the earliest injected step. Specifically, we pool MacNet traces across all three splits and retain those for which the earliest injected step, the responsible agent, and the corresponding error mode can be uniquely identified. Both datasets annotate the responsible agent, the decisive step, and the error mode.

\paragraph{Judges and baselines.}
We evaluate all methods using the same five judges from the Qwen3 and Llama families \citep{qwen3,llama32,llama}. All-at-Once predicts the agent, step, and error mode in one response. Sequential predicts them in that order, using each answer to inform the next. Step-by-Step checks one event at a time, while Binary Search repeatedly narrows the search to half of the remaining events \citep{whowhen,pro}. We also evaluate VerifyMAS-ZS \citep{qiao2026verifymas} and MASPrism \citep{masprism}. As MASPrism focuses on failure localization, we report Who and When for this method. To ensure a fair comparison, we use the official prompts where available and adjust the generation budget to the requirements of each baseline. We further check for truncated responses and rerun affected requests with progressively larger budgets of up to 8,192 tokens. When extracting predictions, we accommodate variations in output formats. We provide the complete inference procedure of \method{} in Appendix~\ref{app:spec}, the prompts used for each prediction in Appendix~\ref{app:prompts}, and the model checkpoints in Appendix~\ref{app:judges}.

\paragraph{Evaluation metrics.}
Following \citet{pro,aegis}, we report accuracy for Who and When, and for What, we report macro-F1 across error modes. Also, following \citet{pro}, we further report Joint, the fraction of traces for which all three predictions are correct. On Pro, we also report All, the unweighted mean of Joint accuracy across frameworks, following
the official leaderboard. On AEGIS, where we evaluate a single framework, MacNet, we additionally report Mean, the mean of the three individual scores. We provide further details on metric computation in Appendix~\ref{app:metrics}.

\begin{table}[t]
\centering
\small
\setlength{\tabcolsep}{3pt}
\renewcommand{\arraystretch}{1.16}
\resizebox{\columnwidth}{!}{%
\begin{tabular}{@{}lrrrrr@{}}
\toprule
 & \multicolumn{2}{c}{Who\&When Pro} & \multicolumn{2}{c}{AEGIS} & \\
\cmidrule(lr){2-3}\cmidrule(lr){4-5}
Configuration & Who & When & Who & When & Wins\\
\midrule
Best baseline & 55.81 & 40.07 & 29.04 & 24.22 & --\\
\method & 65.12 & 50.90 & 45.76 & 42.18 & 20/20\\
\midrule
\multicolumn{6}{@{}l}{\textit{Change from \textsc{AFALens} in percentage points}}\\
Event first ($\max_t F_t$) & $-14.88$ & $-4.33$ & $-7.23$ & $-8.03$ & 12/20\\
w/o retrospective score $D_t$ & $+0.00$ & $-8.35$ & $+0.00$ & $+1.23$ & 19/20\\
w/o predecessor discount & $-6.28$ & $-0.86$ & $-1.19$ & $-4.96$ & 19/20\\
w/o event refinement & $+0.00$ & $-13.70$ & $+0.00$ & $+1.84$ & 15/20\\
\bottomrule
\end{tabular}%
}
\caption{Ablation study on Who and When.
The first two rows report mean accuracy (\%) across five judges. The remaining rows show how each ablation changes accuracy relative to \textsc{AFALens}. For each judge and dataset, we count one win for each metric on which a configuration outperforms all baselines.}
\label{tab:afalens-3}
\end{table}

\begin{table}[t]
\centering
\footnotesize
\setlength{\tabcolsep}{2pt}
\renewcommand{\arraystretch}{1.10}
\begin{tabular*}{\columnwidth}
{@{\extracolsep{\fill}}lrrrrrr@{}}
\toprule
& & \multicolumn{4}{c}{Which view is correct?} & \\
\cmidrule(lr){3-6}
Events & $n$ & $S$ only & $D$ only & Both & Neither
& \method{} \\
\midrule
1--3 & 423 & 16.36 & 38.82 & 7.94 & 36.88 & 51.77 \\
4--8 & 979 & 29.15 & 13.81 & 17.26 & 39.78 & 46.56 \\
9+ & 348 & 11.67 & 11.32 & 0.80 & 76.21 & 18.10 \\
\midrule
All & 1,750 & 22.58 & 19.36 & 11.74 & 46.32 & 42.16 \\
\bottomrule
\end{tabular*}
\caption{Complementarity of the two perspectives on the multi-agent frameworks in Pro. The middle columns show which views correctly identify both Who and When when ranking events independently by $S_t$ and $D_t$. Results are percentages averaged over five judges.}
\label{tab:view-overlap}
\end{table}

\begin{table}[t]
\centering
\fontsize{10}{12.92}\selectfont
\setlength{\tabcolsep}{2.74pt}
\renewcommand{\arraystretch}{1}
\resizebox{\columnwidth}{!}{%
\begin{tabular}{@{}lrrrrrr@{}}
\toprule
 & \multicolumn{3}{c}{Who\&When Pro} & \multicolumn{3}{c}{AEGIS}\\
\cmidrule(lr){2-4}\cmidrule(l){5-7}
Backbone & $U$ & $C$ & both & $U$ & $C$ & both\\
\midrule
Qwen3-4B & $+2.44$ & $+0.06$ & $+2.91$ & $+1.74$ & $+1.40$ & $+1.68$\\
Qwen3-8B & \underline{$-0.23$} & \underline{$-3.08$} & $+2.77$ & $+3.18$ & $+0.09$ & $+3.08$\\
Llama-1B & $+3.57$ & $+3.83$ & $+4.41$ & $+2.12$ & $+1.56$ & $+1.68$\\
Llama-3B & $+4.52$ & $+0.88$ & $+4.47$ & $+1.62$ & \underline{$-0.76$} & $+1.52$\\
Llama-8B & $+0.76$ & \underline{$-5.66$} & $+1.96$ & $+1.02$ & $+0.04$ & $+0.66$\\
\midrule
Wins & 4/5 & 3/5 & \textbf{5/5} & \textbf{5/5} & 4/5 & \textbf{5/5}\\
Min. margin & $-0.23$ & $-5.66$ & $+\mathbf{1.96}$ & $+\mathbf{1.02}$ & $-0.76$ & $+0.66$\\
\bottomrule
\end{tabular}%
}
\caption{Ablation study on What. We report the change in macro-F1 relative to the strongest baseline for each judge. Min.\ margin reports the smallest margin across judges. Underlines indicate negative margins.}
\label{tab:afalens-5}
\end{table}

\subsection{Main Results (RQ1)}

As shown in Table~\ref{tab:afalens-2}, \method{} consistently achieves the highest scores on Who, When, and What across all five judges on both benchmarks. These improvements also extend to complete attribution, with \method{} achieving the highest Joint accuracy in nine of the ten settings and the highest All score with every judge on Pro.

We make three observations. \textbf{First}, different attribution decisions favor different approaches. On Pro, MASPrism consistently outperforms other baselines on Who, whereas the strongest baseline for When and What varies across judges. This observation further motivates decoupling the attribution decisions. \textbf{Second}, the strong localization performance of MASPrism and \method{} suggests that the signals available during inference provide useful evidence for identifying the source of a failure. \textbf{Third}, generating an attribution can itself be challenging and costly. We observe that some Llama judges frequently fail to follow the requested output format or omit essential attribution information. Even when judges follow the instructions, they may terminate the search prematurely or require multiple rounds of generation to reach a decision. These observations highlight the advantage of directly scoring candidate attributions using the signals available during inference, eliminating the need to generate and parse intermediate responses. We further examine localization performance across frameworks in Appendix~\ref{app:framework}.

\subsection{Failure Localization (RQ2)}
\label{sec:failure_localization}

\paragraph{Ablation study on Who and When.}
As shown in Table~\ref{tab:afalens-3}, predicting the responsible agent from the highest-scoring event causes the largest drop in Who on both benchmarks, whereas removing event refinement affects When most on Pro. These results first confirm our motivation to decouple decisions, and also suggest that an action indicative of responsibility may differ from the one that introduced
the error. Furthermore, removing the predecessor discount also reduces Who on both benchmarks, highlighting the importance of accounting for errors propagated from other agents. We further examine the role of message visibility in Appendix \ref{app:visibility}. As shown in Appendix~\ref{app:missed}, selecting the agent first recovers more failures in every length group and more than twice as many overall.

\paragraph{Do the two perspectives locate the different failures?}
To understand when each perspective is informative, we independently rank events by surprisal $S_t$ and retrospective support $D_t$. As shown in Table~\ref{tab:view-overlap}, retrospective support identifies more failures on short traces, whereas surprisal is more informative on traces of intermediate length.

The complementarity is particularly evident on longer traces, where the two perspectives achieve similar accuracy yet rarely succeed on the same examples. Interestingly, \method{} also recovers failures that neither perspective locates independently. To understand the role of agent selection in these cases, we compare ranking all events by the combined score with ranking only the actions of the selected agent. As shown in Appendix~\ref{app:missed}, identifying the agent first recovers more than twice as many of these failures. This advantage holds across all trace length groups.

\begin{table}[t]
\centering
\fontsize{9}{10}\selectfont
\setlength{\tabcolsep}{3pt}
\resizebox{\columnwidth}{!}{%
\begin{tabular}{@{}lrrr@{\hspace{8pt}}rrr@{}}
\toprule
& \multicolumn{3}{c}{Who\&When Pro} & \multicolumn{3}{c}{AEGIS} \\
\cmidrule(lr){2-4}\cmidrule(l){5-7}
Baseline & $n$ & Base & Ours & $n$ & Base & Ours \\
\midrule
All-at-Once & 5,348 & 7.63 & \textbf{15.77} & 862 & 5.48 & \textbf{11.61}\\
Step-by-Step & 1,045 & 6.30 & \textbf{7.88} & 280 & 3.04 & \textbf{8.64}\\
Binary Search & 4,321 & 3.58 & \textbf{10.45} & 183 & 2.89 & \textbf{11.38}\\
Sequential & 4,871 & 11.31 & \textbf{19.86} & 62 & 6.28 & \textbf{9.31}\\
VerifyMAS-ZS & 3,038 & 11.79 & \textbf{16.39} & 144 & 4.16 & \textbf{9.90}\\
\bottomrule
\end{tabular}%
}
\caption{Macro-F1 (\%) for What under correct localization. For each baseline, we pool the $n$ judge--trace pairs on which both the baseline (Base) and \textsc{AFALens} (Ours) correctly identify Who and When.}
\label{tab:afalens-6}
\end{table}

\subsection{Error Mode Identification (RQ3)}
\label{sec:safari-mode-analysis}

\paragraph{Ablation study on What.}
As shown in Table~\ref{tab:afalens-5}, incorporating error definitions improves What over using category names alone for every judge on both benchmarks. The two signals also complement each other on Pro.
For example, with Qwen3-8B, neither signal alone outperforms the strongest baseline, whereas their combination does. One possible explanation is that several definitions may plausibly describe the same action. In such cases, observing which category names gain support from the action may help distinguish among these definitions. The combined score consistently outperforms the strongest baseline across all judges and both benchmarks.

\paragraph{Identifying error modes after correct localization.}
To further isolate improvements in error mode identification, we compare \method{} with each baseline on cases where both correctly identify Who and When using the same judge. As shown in Table~\ref{tab:afalens-6}, \method{} achieves higher macro-F1 than every baseline on both datasets. This advantage also holds over Sequential, which similarly predicts What after identifying Who and When. These results suggest that even after correctly locating the failure, how the judge evaluates candidate error modes matters for identifying what went wrong.

\begin{figure}[!t]
\centering
\includegraphics[width=\linewidth]{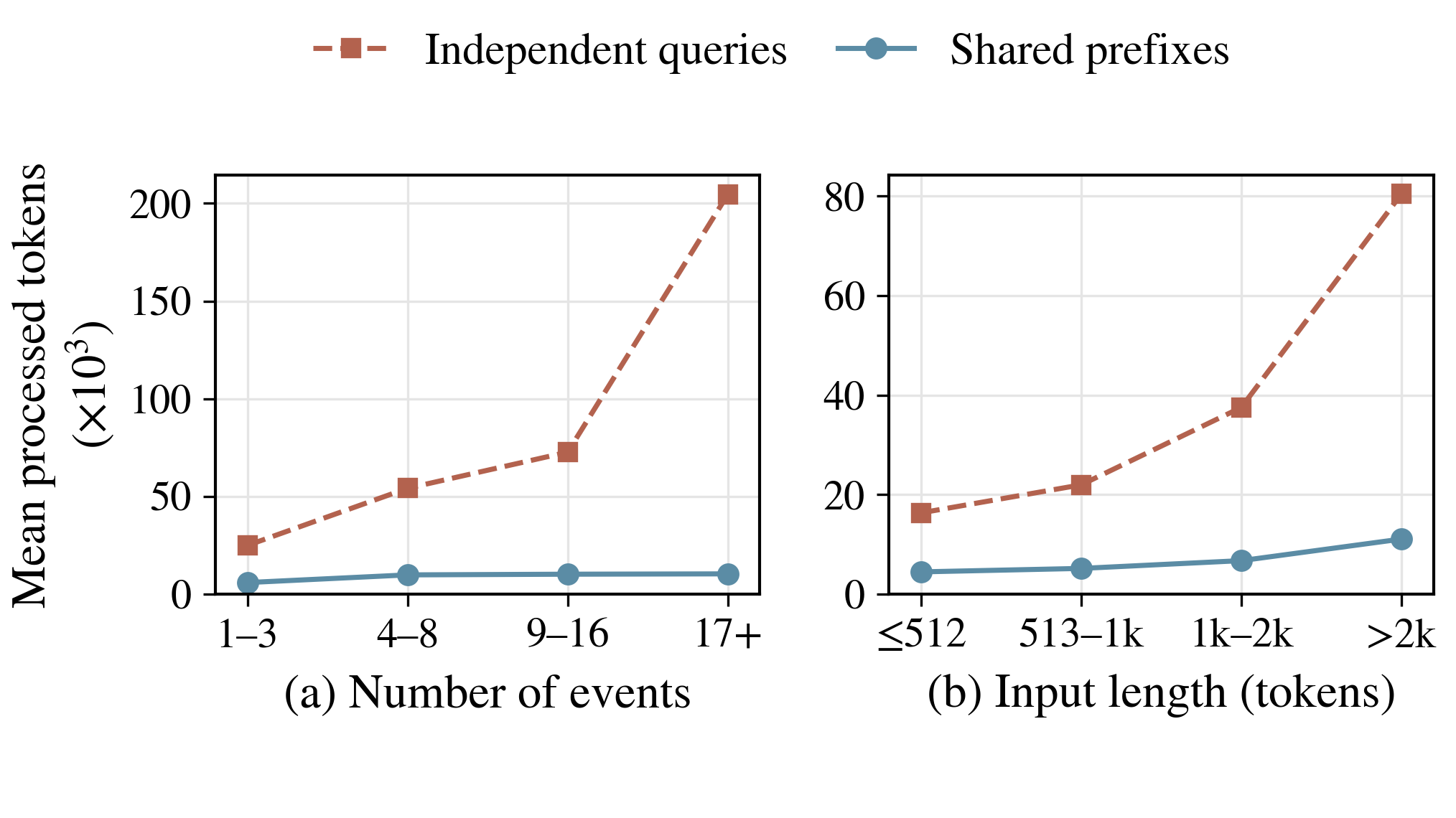}
\caption{Mean number of input tokens processed per trace by Qwen3-8B, grouped by event count (left) and input length (right). Input length measures one pass to score event surprisal.}
\label{fig:safari-cost}
\end{figure}

\begin{table}[t]
\centering
\fontsize{9}{10.4}\selectfont
\setlength{\tabcolsep}{2.2pt}
\renewcommand{\arraystretch}{1.06}
\resizebox{\columnwidth}{!}{%
\begin{tabular}{@{}lrrrr@{}}
\toprule
 & \multicolumn{2}{c}{Who\&When Pro} & \multicolumn{2}{c}{AEGIS}\\
\cmidrule(lr){2-3}\cmidrule(l){4-5}
Method & Qwen3-8B & Llama-1B & Qwen3-8B & Llama-1B\\
\midrule
All-at-Once & 1.832 & 1.318 & 2.173 & 34.643\\
Step-by-Step & \underline{1.104} & 5.838 & \textbf{0.911} & 9.144\\
Binary Search & 2.193 & 8.060 & 1.686 & 0.767\\
Sequential & 2.827 & 17.901 & 2.887 & 19.359\\
VerifyMAS-ZS & 95.944 & 195.982 & 22.508 & 305.531\\
MASPrism$^{\dagger}$ & \textbf{0.980} & \textbf{0.463} & \underline{1.427} & \underline{0.616}\\
\midrule
\method & 2.009 & \underline{0.476} & 1.647 & \textbf{0.378}\\
\bottomrule
\end{tabular}%
}
\caption{Mean time per trace (s) on one NVIDIA A40. \textbf{Bold} and \underline{underlining} mark the fastest and second-fastest methods. $^{\dagger}$MASPrism predicts only Who and When.}
\label{tab:afalens-7}
\end{table}

\subsection{Computational Efficiency (RQ4)}
\label{sec:safari-time}

As shown in Table~\ref{tab:afalens-7}, methods requiring multiple rounds of generation, such as Sequential and VerifyMAS-ZS, incur substantial inference costs. By directly scoring candidate attributions without autoregressive generation, \method{} is faster than even All-at-Once in three of four settings. With Llama-1B, it takes less than half a second per trace on both benchmarks, the shortest time among methods predicting all three attribution fields.

Sharing common prefixes further reduces the number of input tokens processed by approximately $85\%$ on both benchmarks, with greater savings on longer traces (Figure~\ref{fig:safari-cost}). Compared with independent scoring, prefix sharing achieves a $5.6\times$ to $7.6\times$ speedup on an A100 with little change in peak memory. We provide experimental details in Appendix~\ref{app:cost}.

\section{Related Work}
\label{sec:related-work}

\paragraph{Automated Failure Attribution.}
Failure localization in multi-agent systems seeks to identify the responsible agent (\emph{Who}) and the decisive step (\emph{When}) \citep{whowhen}. Tracing errors across agents can benefit from access to their inputs \citep{chen-etal-2026-seeing} and explicit modeling of error propagation \citep{liao2026emfa}. Beyond localization, understanding the underlying error mode (\emph{What}) is important for determining how to correct a failure \citep{cemri2025mast,aegis,pro}. Existing approaches differ in how they organize these attribution decisions. DeFA identifies the responsible agent from the decisive step \citep{deng2026defa}, whereas VerifyMAS first verifies candidate error modes and then identifies the responsible agents \citep{qiao2026verifymas}. However, how the order of these decisions affects attribution performance when all three predictions are required remains underexplored.

\paragraph{Training-Free Failure Attribution.}
Fine-tuning LLMs on annotated execution traces has shown promising results in failure attribution \citep{aegis,qiao2026verifymas}. However, obtaining reliable annotations often requires multiple rounds of expert review \citep{whowhen}. Prompting-based approaches avoid task-specific training, but iterative search can require repeated processing of long execution traces \citep{whowhen,pro}. Recent work suggests that internal model signals offer an alternative source of evidence. Using linear probes, \citet{zheng2026mechanistic} show that hidden states can reveal the correct error step even when the generated response is incorrect. MASPrism further demonstrates that token surprisal and attention weights can support failure localization without additional training or text generation \citep{masprism}. These findings motivate the development of efficient, training-free methods that support both failure localization and error mode identification.

\section{Conclusion}
\label{sec:conclusion}

We presented \method{}, a training-free framework for automated failure attribution that examines an execution trace from two complementary perspectives, reading forward to identify the responsible agent and diagnosing backward to determine when and how the error occurred. Additionally, our findings highlight the value of decoupling these attribution decisions. On multi-agent traces from Who\&When Pro, identifying the agent before locating the decisive step improves localization across all five LLM judges. Furthermore, even when \method{} and the baselines correctly localize the same failures, \method{} more accurately identifies the underlying error modes on both benchmarks. Future work could explore how automated failure attribution can guide the self-improvement of multi-agent systems.
\label{sec:main-end}

\bibliography{references}
\appendix
\providecommand{\method}{\textsc{AFALens}}
\makeatletter
\@ifundefined{c@algorithm}{\newcounter{algorithm}}{}
\makeatother

\section{Inference Details}
\label{app:spec}

The action that points to the responsible agent may differ
from the one that introduced the error. As shown in
Algorithm~\ref{alg:afalens}, we use the former to select
the agent and then revisit all of its actions to locate
the decisive step.

\begin{figure}[t]
\centering
\begin{minipage}{\linewidth}
\refstepcounter{algorithm}\label{alg:safari}\label{alg:afalens}
\hrule height .8pt
\smallskip
\textbf{Algorithm \thealgorithm}\quad \method{} inference
\smallskip\hrule\smallskip
\small
\noindent\textbf{Input}\quad Task $q$, events $e_t=(c_t,a_t,x_t)$,
visible predecessors $V_t$, and error definitions $d_m$.
\par\smallskip
\begin{list}{\arabic{enumi}.}{\usecounter{enumi}\setlength{\leftmargin}{1.6em}\setlength{\labelwidth}{1.25em}\setlength{\topsep}{2pt}\setlength{\itemsep}{2pt}\setlength{\parsep}{0pt}}
\item[]\hspace*{-1.6em}\textit{Read forward and diagnose backward}
\item For each event, compute the mean surprisal $S_t$ of $x_t$
given the information available to $a_t$.
\item Score the same attribution $y_t$ with and without the
recorded actions to obtain
$D_t=\ell_\theta(y_t\mid E)-\ell_\theta(y_t\mid E_{\mathrm{meta}})$.
\item[]\hspace*{-1.6em}\textit{Identify the responsible agent (Who)}
\item For each event, compute the fraction of total surprisal
due to visible predecessors,
$b_t=(\sum_{j\in V_t}S_j)/(\sum_{j=1}^T S_j)$.
Set $b_t=0$ if all $S_t$ are zero.
\item Set $R(a)=\max_{t:\,a_t=a}S_t(1-b_t)$ and select
$\hat a=\arg\max_a R(a)$.
\item[]\hspace*{-1.6em}\textit{Locate the decisive step (When)}
\item Compute $\alpha$ over the full trace.
For each event of $\hat a$, set
$F_t=\log(1+S_t)+\alpha D_t$.
\item Select $\hat t=\arg\max_{t:\,a_t=\hat a} F_t$.
\item[]\hspace*{-1.6em}\textit{Identify the error mode (What)}
\item For each mode, assess how well its definition fits
the selected action and how much the action increases
support for its category name.
\item Select the mode $\hat m$ with the strongest combined support.

\end{list}
\noindent\textbf{Return}\quad $(\hat a,c_{\hat t},\hat m)$.
\par\smallskip\hrule height .8pt
\end{minipage}
\end{figure}

\subsection{Scoring Actions and Attributions}
\label{app:scale}

We score two different pieces of text for each event.
To compute $S_t$, we score the recorded action $x_t$
given the task, the messages visible to $a_t$, and the
current step and agent. To compute $D_t$, we score the
attribution $y_t$ that assigns the error to this event.
For example, if the Coder acts at step~3, we score

\begin{center}
\small\texttt{\{"step":"3","agent":"Coder"\}}
\end{center}
We use teacher forcing to compute the mean log probability
of $y_t$ under context $z$,
\[
\ell_\theta(y_t\mid z)=
\frac{1}{|y_t|}\sum_{i=1}^{|y_t|}
\log p_\theta(y_{t,i}\mid z,y_{t,<i}).
\]
The judge may already favor a particular agent or step
given the task and the order in which agents act. We
therefore score the same attribution on the complete
trace $E$ and on $E_{\mathrm{meta}}$, where we replace
each action with a placeholder. Keeping the task, error
definitions, and event headers fixed lets us measure
how much the actions change support for that attribution.

\paragraph{Selecting the agent and step.}
\label{app:group}
We compute $\alpha$ across the full trace so that its
value is independent of which agent we select.
We use the population standard deviations of the original
$S_t$ and $D_t$ and set $\alpha=\min\{1,\sigma(S)/\sigma(D)\}$
when both vary and $\alpha=1$ otherwise.
If agents tie, we select the one that appears first.
If steps tie, we prefer the higher $S_t$, then the
earlier step.

\subsection{Scoring Error Modes}
\label{app:names}

An incorrect sum can arise from choosing the wrong entries or adding the right entries incorrectly. We ask which definition describes the selected action and compute $U_m$ as the logit of \texttt{Yes} minus that of \texttt{No}.

The task of computing a sum may already suggest an arithmetic error. Seeing the agent exclude a relevant entry can instead point to an error in its selection rule. To capture this distinction, $C_m$ measures how support for the category name changes when the judge sees $x_{\hat t}$. We keep the task, event header, and position fixed and select the mode with the strongest combined support from its definition and name.

Some category names begin with the same tokens. We organize the names in a prefix tree and compare them only where their paths diverge. At a prefix $b$, let $\mathcal L(b)$ contain the valid next tokens and let $v_{m,b}$ continue the name of mode $m$. For context $z$, we compute
\begin{equation}
\label{eq:name}
\pi_m(z)=
\prod_{b\in B_m}
\frac{p_\theta(v_{m,b}\mid z,b)}
     {\sum_{v\in\mathcal L(b)}p_\theta(v\mid z,b)},
\end{equation}
where $B_m$ contains the branch points along the path
to $m$.

\section{Prompts}
\label{app:prompts}

\paragraph{Scoring the recorded actions.}
We insert the task after the following instruction.
\begin{quote}\small\raggedright
Predict the recorded multi-agent execution for the supplied task.
Reproduce the recorded text; do not repair the execution or add explanations.
\end{quote}
We append \texttt{RECORDED EXECUTION} and the events in
recorded order. The attention mask determines which earlier
events are visible when scoring each action.

\paragraph{Scoring candidate attributions.}
We use the following prompt for all candidates in a trace.
Each candidate is a separate continuation of the prompt.

\begin{quote}\small\raggedright
Diagnose the earliest recorded event that introduces an error in this multi-agent execution. Judge the event against the task and the recorded evidence. Later propagation, correction, or additional errors do not change the first-error target. Use the following official error definitions to understand what constitutes an error. Identify the actual event coordinate and its recorded agent, not an option letter. Return only a compact JSON object with string fields in this order: step, agent.

[Task]\par
ERROR DEFINITIONS\par
[Official taxonomy codes, names and descriptions]\par
RECORDED EXECUTION\par
[All recorded event text]\par
FIRST ERROR (JSON):
\end{quote}

For $E_{\mathrm{meta}}$, we retain each event header and
replace the text below it with
\texttt{[Recorded event content not provided.]}.

\paragraph{Identifying the error mode.}
A step identifier may refer to a position within a round.
We also specify where the selected event occurs in the
full trace and how many events follow it.

\begin{quote}\small\raggedright
Judge whether the error at the selected first decisive failure matches the supplied error-mode definition. Use the task and exact step evidence. Answer Yes if this mode describes that error, otherwise No. Return only Yes or No.

[Task]\par
SELECTED STEP\par
[Exact selected event text]\par
OBSERVED RECORD SCOPE\par
Position of the selected event in recorded order: [ordinal] of [total].\par
Number of recorded events after the selected event: [remaining].\par
The end of the supplied record is an observation boundary, not proof of task completion.\par
ERROR-MODE DEFINITION\par
[Official category name]: [Official description]\par
Does this definition describe the error at the selected step?\par
ANSWER:
\end{quote}

We score the category name where it appears in the prompt and read the answer logits at the end. When we hide the action, we retain the header and position information. This query ends as soon as the category name is determined.

\section{Attention Masks and Shared Prefixes}
\label{app:packing}

\paragraph{Visibility during execution.}
When scoring an action, we let each token attend to the task, the events in $V_t$, and the tokens of its own event up to and including itself. We apply the same mask to the event header at every layer so that the header carries only information available to the agent. Each token keeps its position in the recorded trace.

\begin{figure*}[t]
\centering
\begin{minipage}{.46\linewidth}
\centering\small
\begin{tikzpicture}[x=1.32cm,y=.94cm,>=stealth]
\tikzset{tok/.style={draw,rounded corners=2pt,minimum width=7mm,minimum height=5.8mm}}
\node[tok] (p0) at (0,0) {$p_0$};
\node[tok] (p1) at (1,0) {$p_1$};
\node[tok] (a0) at (2,.59) {$a_0$};
\node[tok] (a1) at (3,.59) {$a_1$};
\node[tok] (b0) at (2,-.59) {$b_0$};
\node[tok] (b1) at (3,-.59) {$b_1$};
\draw[->] (p0)--(p1);
\draw[->] (p1)--(a0);\draw[->] (a0)--(a1);
\draw[->] (p1)--(b0);\draw[->] (b0)--(b1);
\foreach \i in {0,1,2,3}{\node at (\i,-1.29) {\i};}
\node[anchor=east,font=\footnotesize] at (-.27,-1.29) {Position ID};
\end{tikzpicture}
\end{minipage}\hfill
\begin{minipage}{.51\linewidth}
\centering\small
\setlength{\arraycolsep}{5.5pt}
$\begin{array}{c|cc|cc|cc}
     &p_0&p_1&a_0&a_1&b_0&b_1\\ \hline
 p_0 &1&0&0&0&0&0\\
 p_1 &1&1&0&0&0&0\\ \hline
 a_0 &1&1&1&0&0&0\\
 a_1 &1&1&1&1&0&0\\ \hline
 b_0 &1&1&0&0&1&0\\
 b_1 &1&1&0&0&1&1
\end{array}$
\end{minipage}
\caption{Two queries share $p_0$ and $p_1$. Both $a_0$ and $b_0$ have position ID 2. A 1 allows the row token to attend to the column token. Neither branch can see the other.}
\label{fig:tree}
\end{figure*}

\paragraph{How do queries share a prefix?}
We build one prefix tree for candidate attributions and another for error modes. Each tree contains the queries with and without the corresponding action text. A token's position ID is its depth in the tree. In Figure~\ref{fig:tree}, $a_0$ and $b_0$ both immediately follow $p_1$, so both have position ID~2.

Let $\operatorname{Anc}(u)$ denote the ancestors of node $u$.
We add the following bias to the attention scores before
the softmax,
\[
 B_{uv}=\begin{cases}
 0 & v\in\operatorname{Anc}(u)\cup\{u\},\\
 -\infty & \text{otherwise}.
 \end{cases}
\]
Each token sees the same predecessors at the same positions as in a separate query. This preserves the attention computation at every layer and gives the same logits in exact arithmetic. Scoring the recorded actions and the two trees takes three forward passes per trace.

\section{Data and Evaluation}
\label{app:data}

\subsection{What Could Each Agent Observe?}
\label{app:traces}

In Debate and DyLAN, the log lists replies in sequence even when agents respond in parallel. We give agents in the same round a shared history $V_t$ containing the messages from earlier rounds. For the other Pro frameworks and MacNet in AEGIS, we include all preceding events. We use $V_t$ both to score the current action and to determine which predecessors contribute to its discount.

\subsection{Scoring Rules}
\label{app:metrics}

\paragraph{Who and When.}
On Pro, we use the benchmark scorer to match agent names and step identifiers, including accepted alternatives. We average accuracy across multi-agent frameworks for Who and across all frameworks for When, giving each framework equal weight. On AEGIS, we compare predictions with \texttt{faulty\_agent} and \texttt{first\_error\_step} and average over traces.

\paragraph{What.}
We report macro-F1 on both benchmarks. We compute F1 for each mode present in the reference labels and average across modes with equal weight. We use the primary label on Pro and \texttt{first\_error\_type} on AEGIS.

\paragraph{Joint, All, and Mean.}
Joint measures the fraction of traces for which all three predictions are correct. On Pro, we accept alternative annotations for Joint and compute All as the unweighted mean of Joint accuracy across the eight frameworks. On AEGIS, we use exact matches for Joint and compute Mean as the arithmetic mean of Who accuracy, When accuracy, and What macro-F1.

\paragraph{Error mode identification after correct localization.}
For each baseline, we pool the judge--trace pairs on which both the baseline and \method{} correctly identify the agent and step. We compute macro-F1 over the reference error modes in this set and report the results in Table~\ref{tab:afalens-6}.

\subsection{LLM Judges}
\label{app:judges}

We use the checkpoints in Table~\ref{tab:checkpoints} on both benchmarks. We apply each judge's chat template with a fixed reference date and disable thinking for Qwen3. We run \method{} in BF16 and compute token log probabilities in FP32. Each forward pass accommodates up to 16,384 tokens, including all branches of a shared prefix tree.

\begin{table}[!t]
\centering\fontsize{9}{10.6}\selectfont
\setlength{\tabcolsep}{2pt}
\begin{tabular*}{\linewidth}{@{\extracolsep{\fill}}ll@{}}
\toprule
Backbone & Checkpoint\\
\midrule
Qwen3-4B & \texttt{Qwen/Qwen3-4B}\\
Qwen3-8B & \texttt{Qwen/Qwen3-8B}\\
Llama-1B & \texttt{meta-llama/Llama-3.2-1B-Instruct}\\
Llama-3B & \texttt{meta-llama/Llama-3.2-3B-Instruct}\\
Llama-8B & \texttt{meta-llama/Llama-3.1-8B-Instruct}\\
\bottomrule
\end{tabular*}
\caption{Checkpoint identifiers for the five judges.}
\label{tab:checkpoints}
\end{table}

\section{Additional Results}
\label{app:ablations}

\paragraph{First-step baseline.}
We consider a simple baseline that always selects the first step and its corresponding agent. On Pro, this strategy identifies the responsible agent much more often than the decisive step, suggesting that the agent acting first may introduce the decisive error later in the execution. On AEGIS, the same strategy rarely identifies either, highlighting the importance of examining the agents' actions to determine responsibility.

\paragraph{Retrospective support.}
As shown in Table~\ref{tab:diagnostic_control}, adding $D_t$ to surprisal improves both When and $\mathrm{Loc}_b$ for every judge on Pro. Here $\mathrm{Loc}_b$ measures how often both the agent and step are correct, averaged equally across frameworks. We hold the predicted agent fixed, so the gains come from distinguishing the decisive step from other actions by the same agent.

Llama-1B illustrates why we score each attribution twice. A step can receive a high score from its position and agent name alone. For this judge, adding the full-trace score to surprisal reduces localization accuracy. Using the change in support once the judge sees the actions improves accuracy over surprisal alone.

\subsection{Localization by Framework}
\label{app:framework}

\begin{table}[!t]
\centering
\footnotesize
\setlength{\tabcolsep}{3pt}
\renewcommand{\arraystretch}{1.05}
\resizebox{\columnwidth}{!}{%
\begin{tabular}{@{}lrrrr@{}}
\toprule
Framework & $n$ & MASPrism & \method & $\Delta$ \\
\midrule
SmolAgents   & 3,276 & 5.07  & \textbf{38.12} & $+33.05$ \\
MathChat     & 920   & 20.43 & \textbf{22.89} & $+2.46$  \\
Magentic-One & 811   & 10.75 & \textbf{35.76} & $+25.01$ \\
Debate       & 445   & 13.89 & \textbf{35.60} & $+21.71$ \\
AlfAgent     & 311   & 7.85  & \textbf{51.90} & $+44.05$ \\
MacNet       & 261   & 57.16 & \textbf{77.85} & $+20.69$ \\
DyLAN        & 152   & \textbf{12.76} & 12.63 & $-0.13$ \\
MetaGPT      & 81    & 82.22 & \textbf{82.72} & $+0.49$ \\
\midrule
Mean ($\mathrm{Loc}_b$) & & 26.27 & \textbf{44.68} & $+18.42$ \\
\bottomrule
\end{tabular}%
}
\caption{Localization accuracy (\%) by framework in Pro. We average over five judges within each framework. $\Delta$ is the difference between \method{} and MASPrism before rounding. The last row gives each framework equal weight.}
\label{tab:framework_readout}
\end{table}

The gains over MASPrism in Table~\ref{tab:framework_readout} extend to both single-agent and multi-agent settings. SmolAgents, MathChat, and AlfAgent offer a direct test of step selection. Since one agent performs every action, the improvement comes entirely from locating its decisive error. In Magentic-One, Debate, and MacNet, \method{} also improves localization when the judge must choose among agents.

\subsection{How Does Message Visibility Affect Attribution?}
\label{app:visibility}

In a parallel exchange, a judge that reads replies in log order can use one agent's answer to predict another's. We test the effect of this extra information with Llama-1B on Pro. Standard causal attention and an explicit causal mask give nearly identical results when both expose all earlier replies. Giving the judge the same history as the acting agent improves both Who and When, with a larger gain for Who.

\begin{table*}[!t]
\centering
\fontsize{9}{10}\selectfont
\setlength{\tabcolsep}{3pt}
\renewcommand{\arraystretch}{1}
\begin{tabular*}{\textwidth}{@{\extracolsep{\fill}}lrrrrrr@{}}
\toprule
\multicolumn{7}{@{}l}{\textbf{(a) Mean input tokens processed per trace on the full evaluation sets}}\\
 & \multicolumn{3}{c}{Who\&When Pro} & \multicolumn{3}{c}{AEGIS}\\
\cmidrule(lr){2-4}\cmidrule(l){5-7}
Backbone & Independent & Shared & Reduction & Independent & Shared & Reduction\\
\midrule
Qwen3-4B & 54,494 & 8,502 & 84.4\% & 61,267 & 9,040 & 85.2\%\\
Qwen3-8B & 55,258 & 8,547 & 84.5\% & 61,172 & 9,033 & 85.2\%\\
Llama-1B & 55,414 & 8,297 & 85.0\% & 60,790 & 8,793 & 85.5\%\\
Llama-3B & 55,016 & 8,274 & 85.0\% & 60,750 & 8,790 & 85.5\%\\
Llama-8B & 54,953 & 8,270 & 85.0\% & 60,749 & 8,790 & 85.5\%\\
\midrule
\end{tabular*}\par
\nointerlineskip
\begin{tabular*}{\textwidth}{@{\extracolsep{\fill}}llrrrrrr@{}}
\multicolumn{8}{@{}l}{\textbf{(b) Time and peak memory on 16 Pro and seven AEGIS traces using one NVIDIA A100 (40\,GB)}}\\
 & & \multicolumn{2}{c}{Time per trace (s)} & & \multicolumn{2}{c}{Peak memory (GiB)} & Input tokens\\
\cmidrule(lr){3-4}\cmidrule(lr){6-7}
Backbone & Dataset & Independent & Shared & Speedup & Independent & Shared & saved\\
\midrule
Qwen3-8B & Pro & 7.955 & 1.045 & 7.61$\times$ & 16.22 & 16.26 & 87.4\%\\
 & AEGIS & 5.773 & 0.844 & 6.84$\times$ & 15.87 & 15.87 & 85.8\%\\
Llama-1B & Pro & 1.848 & 0.307 & 6.01$\times$ & 3.02 & 3.02 & 87.5\%\\
 & AEGIS & 1.362 & 0.242 & 5.63$\times$ & 2.81 & 2.81 & 86.3\%\\
\bottomrule
\end{tabular*}
\caption{Effect of prefix sharing in \method{}. Both settings score the same candidates and include event surprisal. The last column of (b) reports token savings on the timed subset.}
\label{tab:afalens-13}\label{tab:prefix-cost}
\end{table*}

\begin{table}[!t]
\centering
\fontsize{9}{10.4}\selectfont
\setlength{\tabcolsep}{2.2pt}
\renewcommand{\arraystretch}{1.06}
\resizebox{\columnwidth}{!}{%
\begin{tabular}{@{}lrrrr@{}}
\toprule
 & \multicolumn{2}{c}{Who\&When Pro} & \multicolumn{2}{c}{AEGIS}\\
\cmidrule(lr){2-3}\cmidrule(l){4-5}
Method & Qwen3-8B & Llama-1B & Qwen3-8B & Llama-1B\\
\midrule
All-at-Once & 17.03 & 2.97 & 16.44 & 2.81\\
Step-by-Step & \textbf{15.83} & 2.97 & \textbf{15.51} & 2.72\\
Binary Search & \underline{16.04} & \textbf{2.71} & \underline{15.83} & \textbf{2.51}\\
Sequential & 16.69 & \underline{2.84} & 16.30 & \underline{2.70}\\
VerifyMAS-ZS & 23.24 & 5.01 & 20.08 & 4.25\\
MASPrism$^{\dagger}$ & 17.17 & 3.43 & 16.69 & 3.24\\
\midrule
\method & 16.26 & 2.98 & 15.87 & 2.81\\
\bottomrule
\end{tabular}%
}
\caption{Peak GPU memory (GiB) for the A40 runs reported in
Table~\ref{tab:afalens-7}.
\textbf{Bold} and \underline{underlining} mark the lowest
and second-lowest values in each column.
$^{\dagger}$MASPrism predicts Who and When only.}
\label{tab:afalens-14}\label{tab:memory-a40}
\end{table}

\section{What Does Selecting the Agent First Recover?}
\label{app:missed}

For each judge on Pro's multi-agent frameworks, we identify traces where both individual rankings, by $S_t$ and by $D_t$, fail to locate the correct agent and step.

We then compare two ways of ranking events by $F_t$. Restricting the search to the selected agent recovers more than twice as many of these failures as ranking all events together. The advantage holds in every length group. On traces with at least nine events, a third of the failures that \method{} localizes correctly come from this subset.

An agent can make a mistake at one step and reveal it in a later action. Selecting the agent first lets us use the later action to identify who was responsible and the completed trace to locate the earlier decision.

\begin{table*}[!t]
\centering
\fontsize{9}{10}\selectfont
\setlength{\tabcolsep}{3.2pt}
\renewcommand{\arraystretch}{1}
\begin{tabular*}{\textwidth}{@{\extracolsep{\fill}}lrrrrrrrr@{}}
\toprule
 & & \multicolumn{2}{c}{Surprisal only} & \multicolumn{2}{c}{Full trace} & \multicolumn{2}{c}{Matched support} & \\
\cmidrule(lr){3-4}\cmidrule(lr){5-6}\cmidrule(lr){7-8}
Backbone & Who & When & $\mathrm{Loc}_b$ & When & $\mathrm{Loc}_b$ & When & $\mathrm{Loc}_b$ & Step changed\\
\midrule
Qwen3-4B & 67.66 & 45.81 & 37.97 & 54.60 & 51.17 & \textbf{57.32} & \textbf{52.36} & 775\\
Qwen3-8B & 67.13 & 46.36 & 37.95 & \textbf{56.66} & \textbf{50.31} & 56.08 & 49.79 & 619\\
Llama-1B & 62.93 & 39.54 & 31.19 & 37.06 & 29.89 & \textbf{41.93} & \textbf{35.51} & 1,044\\
Llama-3B & 63.55 & 39.50 & 31.36 & 39.87 & 33.12 & \textbf{46.89} & \textbf{40.48} & 1,200\\
Llama-8B & 64.35 & 41.56 & 32.99 & 49.87 & 43.92 & \textbf{52.27} & \textbf{45.29} & 1,686\\
\midrule
Mean & 65.12 & 42.55 & 34.29 & 47.61 & 41.68 & \textbf{50.90} & \textbf{44.68} & 1,064.8\\
\bottomrule
\end{tabular*}
\caption{Localization accuracy (\%) on Pro with the predicted agent held fixed. We compare $\log(1+S_t)$ alone with two additions, $\alpha\ell_\theta(y_t\mid E)$ and $\alpha D_t$. We compute $\alpha$ separately for each retrospective score. The last column counts traces for which the two retrospective scores select different steps. \textbf{Bold} marks the best result.}
\label{tab:afalens-8}\label{tab:diagnostic_control}
\end{table*}

\section{Computational Cost}
\label{app:cost}

\subsection{End-to-End Comparison}
\label{app:end_to_end}

As shown in Table~\ref{tab:memory-a40}, \method{} evaluates multiple candidate events and error modes with peak memory usage comparable to All-at-Once. It also uses less memory than MASPrism across both judges and benchmarks. Together with the runtime results in Table~\ref{tab:afalens-7}, these findings demonstrate the efficiency of evaluating multiple candidate attributions through shared computation.

\begin{figure}[t]
\centering
\IfFileExists{figures/shared_execution_cost.png}
  {\includegraphics[width=\linewidth]{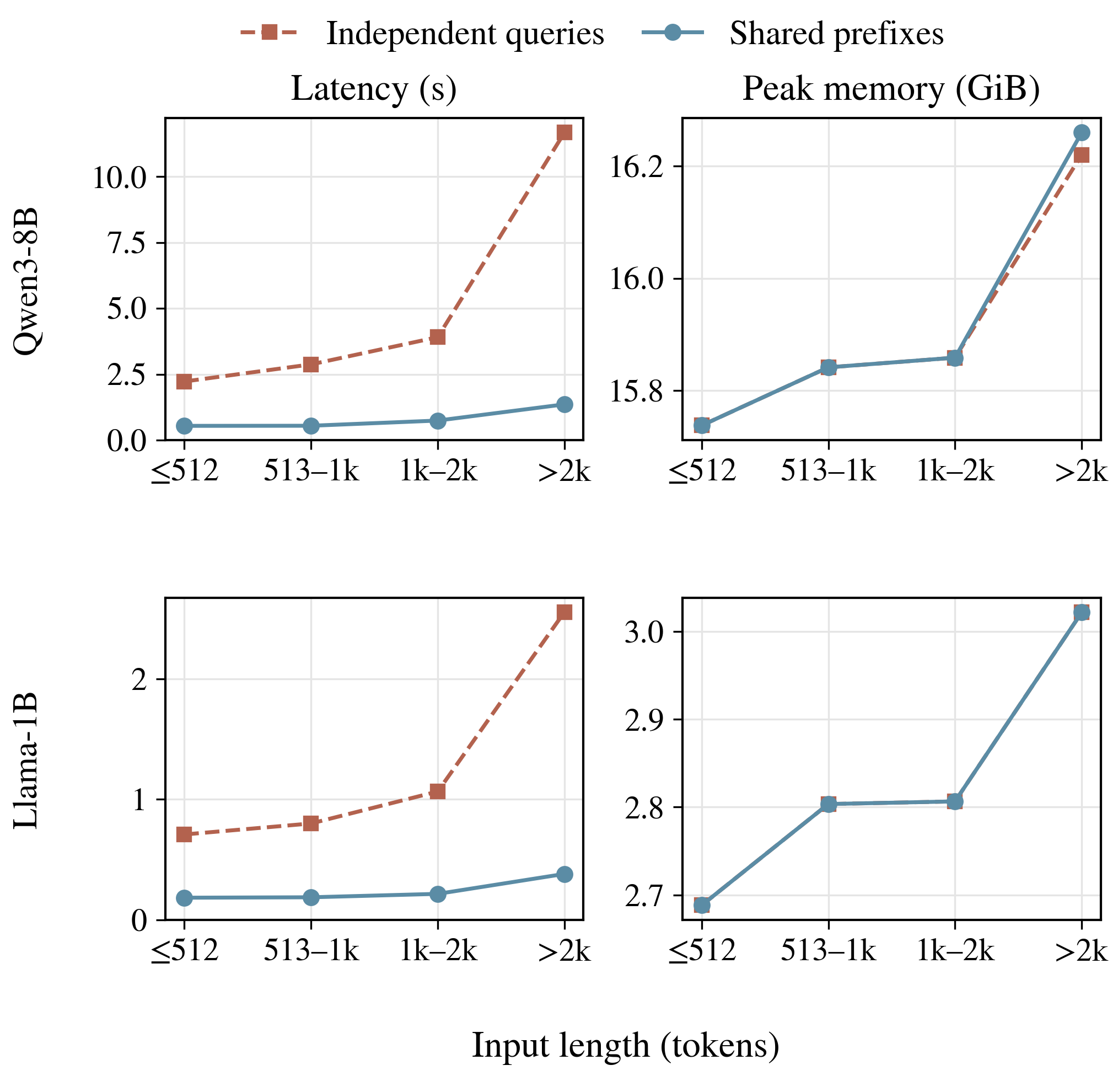}}

\caption{Time per trace and peak memory by input length.}
\label{fig:execution_cost}
\end{figure}

\paragraph{Trace selection.}
To cover different computational workloads, we group traces within each dataset separately by event count (1--3, 4--8, 9--16, and 17 or more events) and input length (up to 512, 513--1,024, 1,025--2,048, and over 2,048 tokens). Within each nonempty group, we select traces at the 25th and 75th percentiles of input length and take the union of these selections, yielding 16 Pro and seven AEGIS traces.

\paragraph{Timing protocol.}
We use the Qwen3-8B tokenizer for trace selection and evaluate all methods and both judges on the same traces using an NVIDIA A40. After warmup, we time each trace twice, including prompt construction, tokenization, inference, and output processing. We synchronize the
GPU at both timing boundaries and include model weights in peak memory.

\subsection{Effect of Prefix Sharing}
\label{app:paired_execution}

Each additional event introduces a candidate attribution and lengthens the context shared by all candidates. Consequently, the cost of independently evaluating candidates grows with both the number of events and the length of the execution trace.

\paragraph{Input tokens.}
Sharing a prefix of length $L$ across $K$ queries saves $(K-1)L$ input tokens. As shown in Table~\ref{tab:prefix-cost}(a), prefix sharing consistently reduces the number of input tokens processed across all judges and both benchmarks. We count each token in the shared prefix tree once and include the cost of computing event surprisal in both settings.

\paragraph{Time cost.}
We follow the sampling procedure described in Appendix~\ref{app:end_to_end} using each judge's tokenizer. For each trace, we fix the selected event so that independent and shared execution evaluate identical candidates. We measure both settings twice after warmup and reverse their execution order on the second run.

As shown in Table~\ref{tab:prefix-cost}(b), both judges benefit from prefix sharing across the two benchmarks. Figure~\ref{fig:execution_cost} further shows that the time savings increase with input length. As the execution history grows, each candidate reuses a longer prefix, making shared execution particularly effective for long traces while keeping peak memory nearly unchanged.

\end{document}